\documentclass[12pt,epsfig,citesort,svgnames,dvipsnames]{article}
\usepackage{multicol}
\usepackage[all]{xy}
\usepackage{graphicx}
\usepackage{todonotes}
\usepackage{amsmath}
\usepackage{amssymb}
\usepackage{amsfonts}
\usepackage{amsthm}

\usepackage{amscd}
\usepackage{latexsym}
\usepackage[official]{eurosym}
\usepackage[english]{babel}
\usepackage[T1]{fontenc}
\usepackage[utf8]{inputenc}
\usepackage{authblk}
\usepackage{natbib}
\usepackage{xcolor}
\usepackage{hyperref}
\usepackage[nottoc]{tocbibind}
\hypersetup{
colorlinks=true,
citecolor=WildStrawberry,
anchorcolor=Black,
filecolor=cyan,
menucolor=magenta,
runcolor=cyan,
linkcolor=RoyalBlue,
linktoc=page, 
urlcolor=TealBlue}

\title{\bf {Too Many Perspectives, Not World Enough: A Metaphysical Appraisal of Relational Quantum Mechanics}}
\author{Andrea Oldofredi
\thanks{\href{mailto:aoldofredi@letras.ulisboa.pt}{aoldofredi@letras.ulisboa.pt}}}
\affil{\normalsize University of Lisbon, School of Arts and Humanities, Centre of Philosophy}
\author{Antonio Vassallo
\thanks{\href{mailto:antonio.vassallo@pw.edu.pl}{antonio.vassallo@pw.edu.pl}}}
\affil{\normalsize Faculty of Administration and Social Sciences, Warsaw University of Technology, Plac Politechniki 1, 00-661 Warsaw, Poland}

\date{}

\begin{document}
\maketitle

\begin{center}
Accepted for publication in \emph{Erkenntnis}.
\end{center}

\begin{abstract}
This paper examines the metaphysical foundations of Relational Quantum Mechanics (RQM), focusing on the tension between its perspectival conception of reality and attempts to recover robust realist objectivity. We identify a dilemma for attempts to combine these commitments. In its most radical formulation, RQM offers a naturalistic perspectivism centered on mind-independent yet observer-relative physical facts. This is a coherent philosophical option that deliberately departs from standard metaphysical scientific realism. Relative to the robust conception of scientific realism adopted here, however, it does not supply the world-building structure needed to explain how relative facts jointly constitute a single, coherent reality. Our contribution is to clarify this dialectic and assess the metaphysical costs of strengthening RQM's realist structure from within. We focus on the strong ontological version of RQM with the Cross-Perspective Links (CPL) principle developed by Adlam and Rovelli. CPL is intended to enable intersubjective agreement under appropriate physical conditions by linking records across perspectives. We argue that this strong reading commits RQM to observer-independent quantum events and global consistency constraints. It also requires RQM to account for the physical structures that preserve information over time. These commitments sit uneasily with the relational principles of the original formulation. RQM can therefore preserve its distinctive character by embracing a minimal or perspectival realism. If it instead seeks robust realist objectivity through CPL, it acquires metaphysical commitments that compromise part of that character.
\end{abstract}

\tableofcontents

\section{Introduction}
\label{sec:1}

Rivers of ink have been spilled in recent years on the relational interpretation of quantum mechanics (RQM). Originally proposed by Carlo Rovelli \citep{669}, RQM has sparked significant philosophical debate for its radical shift away from observer-independent states and absolute facts toward a conception of reality composed of interaction-relative facts between physical systems. Despite its popularity and growing influence in the philosophy of quantum mechanics, significant concerns remain regarding the conceptual and metaphysical viability of RQM. Recent discussions have focused, among other issues, on measurement and on the emergence of stable, communicable facts \citep{766, 767, 813, Stacey:2022, 768, Lewis:2024}. At the same time, recent work by Rovelli and collaborators has made explicit that RQM is intended as a form of naturalistic perspectivism rather than as a version of standard metaphysical realism \citep{814,820,821}. In particular, \citet{820} reject the demand for a perspective-independent total reality, while \citet{821} formulate relative facts in terms of physical information associated with commutative subalgebras of observables and explain objectivity through the agreement and merging of perspectives. RQM is therefore realist in a minimal sense: its facts are physical and mind-independent, even though they do not form a single observer-independent inventory.

Hence, in its radical form, RQM can preserve its relational core by adopting a minimal or perspectival form of realism. On this reading, physical facts are perspective-relative, and scientific objectivity is reconstructed through stable records and agreement between appropriately coupled perspectives. This is a coherent and philosophically significant option. It is also one of the main reasons why RQM is interesting: it explores a naturalistic alternative to robust metaphysical scientific realism while remaining realist in a minimal, non-instrumentalist sense.

These perspectival formulations should be distinguished from attempts within the broader RQM literature to articulate a more determinate metaphysical picture. Rovelli has sometimes described RQM as occupying a middle ground between the ``radical anti-realism'' of the Copenhagen interpretation and the ``strong realism'' of the de Broglie--Bohm interpretation \citep[see, e.g.,][section 4(b)]{773}. One attempt to develop this middle ground treats the collection of relative quantum events as a sparse ontology of flashes \citep[section 3.2]{774}. Other work has pursued a constructive metaphysics for RQM, for instance by defining physical systems as mereological bundles of observer-dependent properties and by reading RQM as compatible with moderate structural realism \citep{old, Pas}, or by providing RQM with an ontology of dispositions \citep{Dorato}, or by interpreting RQM as an instance of full-fledged ontic structural realism \citep{Cand}. Most importantly for our purposes, \citet{Adlam:2023} introduce the Cross-Perspective Links (CPL) principle and propose a version of RQM in which quantum events are observer-independent, although variable values and quantum states remain relational. Far from exhausting the possible versions of RQM, these proposals are better understood as attempts to strengthen its metaphysical or intersubjective structure. They therefore raise a philosophical question about the status of RQM itself: how much realist structure can be added to the framework before its original relational core is compromised?

Our aim is to clarify this dialectic. We distinguish two issues that are often run together. The first concerns RQM's relation to robust scientific realism. Following \citet[section 1.2]{664}, scientific realism can be understood as involving metaphysical, semantic, and epistemic dimensions: the world described by science exists independently of our minds, scientific claims are truth-apt descriptions of that world, and successful science gives us knowledge of it. RQM can accept part of this package, since its relative facts are physical and mind-independent. The more demanding question is whether such facts jointly constitute a single, coherent reality of the kind normally presupposed by robust scientific realism. RQM may coherently decline this demand. Asking the question nevertheless identifies the metaphysical commitments it thereby rejects and the pressure that motivates attempts to secure a stronger form of objectivity.

The second issue concerns the internal cost of such strengthening. To make this cost explicit, we draw on David Lewis' account of world-building relations \citep{284}. On Lewis' account, a world requires more than a plurality of facts or events. Its constituents must be tied together by relations capable of making them parts of one reality. Our use of Lewis is diagnostic. It provides a clear way of formulating what robust scientific realism ordinarily requires: an account of how the facts described by a theory hang together as facts of one world. Applied to RQM, this framework brings out the relevant tension. A radically perspectival RQM can reject the demand for an observer-independent totality of facts. In that case, the absence of a world-building structure marks the boundary between perspectival and robust realism. A metaphysically strengthened version of RQM can instead attempt to recover such a structure, but the devices introduced for this purpose may sit uneasily with the relational foundations of the view.

This is where recent developments in RQM become especially important. As already mentioned, \citet{Adlam:2023} introduce CPL to connect measurement records across perspectives. CPL guarantees that, when information about a measurement outcome is physically stored in one system and later accessed under appropriate conditions by another, the later outcome matches the earlier one. It is intended to secure intersubjective agreement and to prevent different perspectives from remaining permanently disconnected. CPL is therefore a powerful and philosophically revealing move. It shows how RQM can try to recover a stronger form of objectivity from within the relational framework.

We argue that this strong implementation changes the metaphysical profile of RQM. In addition to making quantum events observer-independent, it imposes consistency constraints across linked perspectives. We further argue that its account of physically accessible information requires an enduring physical basis capable of preserving that information over time. These commitments are difficult to reconcile with the radical relationalism of the original view. The result is a dilemma for attempts to combine RQM's perspectival foundations with robust realist objectivity. \citet{815} develop a related dilemma. They draw on \citet{Moore:1997}, who argues that reality can be represented from no particular point of view. The premise they adopt is weaker: scientific realism requires that it be possible to give a unified account of how the same reality makes representations from different perspectives true. Such an account may itself be perspectival. They argue that original RQM cannot provide such an account and that absolute quantum states offer the best explanation of the agreement secured by CPL as implemented by Adlam and Rovelli. Our analysis asks what relations would make relative facts parts of one world, an explanatory burden that minimal realism need not take on. Both arguments identify a tension between this implementation of CPL and radical relationalism. In our analysis, that tension arises at the level of events and records even if quantum states remain relative.


The plan of the paper is as follows. In section \ref{sec:2}, we provide a brief introduction to the RQM framework, with particular emphasis on the notions of relative facts and stable facts. These are central concepts within recent formulations of RQM, and understanding their function will be crucial for the analysis that follows. In section \ref{sec:3}, we examine the relation between RQM and robust scientific realism. The aim of this section is classificatory: we clarify the sense in which radical RQM departs from metaphysical scientific realism and what this departure implies for the kind of realism RQM can sustain. In section \ref{sec:4}, we turn to RQM with CPL, distinguishing the strong ontological implementation proposed by \citet{Adlam:2023} from a weaker, perspective-internal reading. Section \ref{sec:5} offers a critical assessment of the strong implementation, addressing tensions related to the status of quantum states, the role of decoherence, and the metaphysical consequences of observer-independent quantum events. Finally, in section \ref{sec:6}, we draw the consequences of the analysis for the future prospects of RQM as a relational interpretation of quantum mechanics.

\section{Relational Quantum Mechanics in a Nutshell}
\label{sec:2}

One influential formulation of RQM characterizes the interpretation through six principles. Following \citet{769}, these are:\footnote{We use this six-principle formulation as our baseline because \citet{Adlam:2023} introduce CPL by modifying one of its principles. This presentation is not intended to exhaust later developments, including the information-theoretic reformulation of \citet{821} mentioned in section \ref{sec:1}.}

\begin{itemize}
\item [RQM1] \textbf{Events are relative}: In RQM, events happen relative to any physical system and occur during interactions between systems. For instance, when system $A$ interacts with system $B$, the value of a variable in $B$ actualizes relative to $A$, but this fact remains relational.

\item [RQM2] \textbf{No hidden variables}: RQM does not require any hidden variables to explain quantum events. Any variable that exists in the causal past of an observer must be a quantum event within that observer's perspective. This avoids the additional ontological baggage that other interpretations, such as de Broglie-Bohm theory, introduce.

\item [RQM3] \textbf{Intrinsic relations}: The relations between systems are intrinsic and independent of external influences. The state of system $B$ relative to system $A$ depends only on $A$'s observations of $B$ and their shared history of interactions.

\item [RQM4] \textbf{Relative comparisons}: Comparisons between events relative to different systems must be made with respect to a third system. It is meaningless to compare events across systems in an absolute sense; the comparison is always system-relative.

\item [RQM5] \textbf{Correlations}: Interactions between systems $A$ and $B$ can result in correlations that are detectable by a third system $C$. Relative to $C$, the interaction between $A$ and $B$ may involve a unitary evolution, leading to potential entanglement of their quantum states.

\item [RQM6] \textbf{Shared facts}: When systems share a consistent basis of measurement, stable facts can emerge across systems. For example, if system $C$ measures system $A$ on the same basis as system $B$ did, the values obtained by $C$ and $B$ will agree after appropriate interactions.
\end{itemize}

In the formulation summarized above, two central notions are \emph{relative facts} and \emph{stable facts} \citep{696}. A relative fact obtains for a physical system through an interaction with another system. For example, if system $A$ measures a physical magnitude of system $B$, the fact that $B$ has a particular value of that magnitude obtains relative to $A$. It is a physical and mind-independent fact whose domain of validity remains system-relative. RQM therefore departs from the traditional picture of an observer-independent inventory of facts without assigning any fundamental role to consciousness or agency.

Some relative facts become stable for a wider class of systems through decoherence. In the usual formal treatment, interaction with the environment entangles the relevant system with environmental degrees of freedom. Once the latter are traced out, interference terms become negligible for a suitable class of observables, and the reduced state can be treated, for all practical purposes, as a classical mixture. In RQM, this explains why later interactions are overwhelmingly likely to preserve the same effective record. Decoherence does not produce an absolute fact or select a unique outcome. It explains the persistence and communicability of a fact once an interaction has produced a relative event. Relative and stable facts therefore differ in their scope: a relative fact obtains within a particular physical perspective, whereas a stable fact can be reliably recovered across a wider range of interactions and can consequently be treated as objective for practical purposes. It nevertheless remains relational rather than absolute.

To better understand RQM's spirit, let us consider an idealized quantum experiment involving three systems:

\begin{itemize}
\item System $A$: A Schr\"odinger's cat setup where a cat and a decay-triggered poison are confined within a box.
\item System $B$: A human observer outside the box but inside a sealed room, with no direct interaction with system A.
\item System $C$: Another human observer outside the room, who has no interaction with anything inside the room.
\end{itemize}

\begin{figure}[h!]
\begin{center}
\includegraphics[scale=0.2]{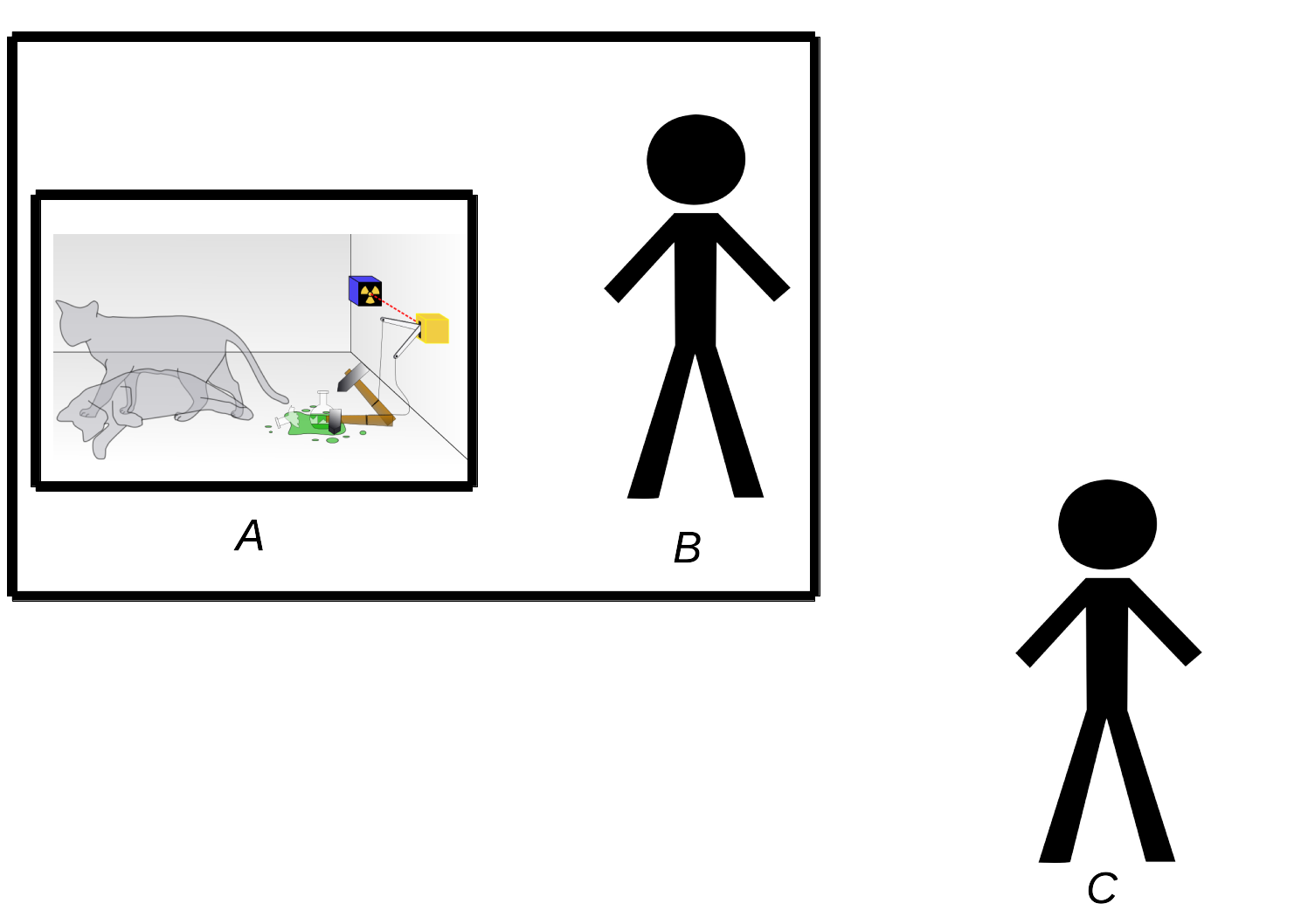}
\caption{Step 1: $A$, $B$, and $C$ do not interact. According to RQM, no stable fact is shared among them.}
\label{fig1}
\end{center}
\end{figure}

According to RQM, at the initial stage some fact exists relative to the cat inside the box (figure \ref{fig1}). The atom that triggers the release of the poisonous agent either decays or it does not, but this outcome is meaningful only relative to the cat. For the observers $B$ and $C$, by contrast, there is no fact relative to them about what has occurred inside the box. This has to be understood not merely in the epistemic sense of ``not knowing what's going on inside the box'' but in a more radical, ontic sense: no fact exists for $B$ or $C$ about the state of the atom or the cat. The key insight here is that relative facts depend on interactions between systems.

\begin{figure}[h!]
\begin{center}
\includegraphics[scale=0.2]{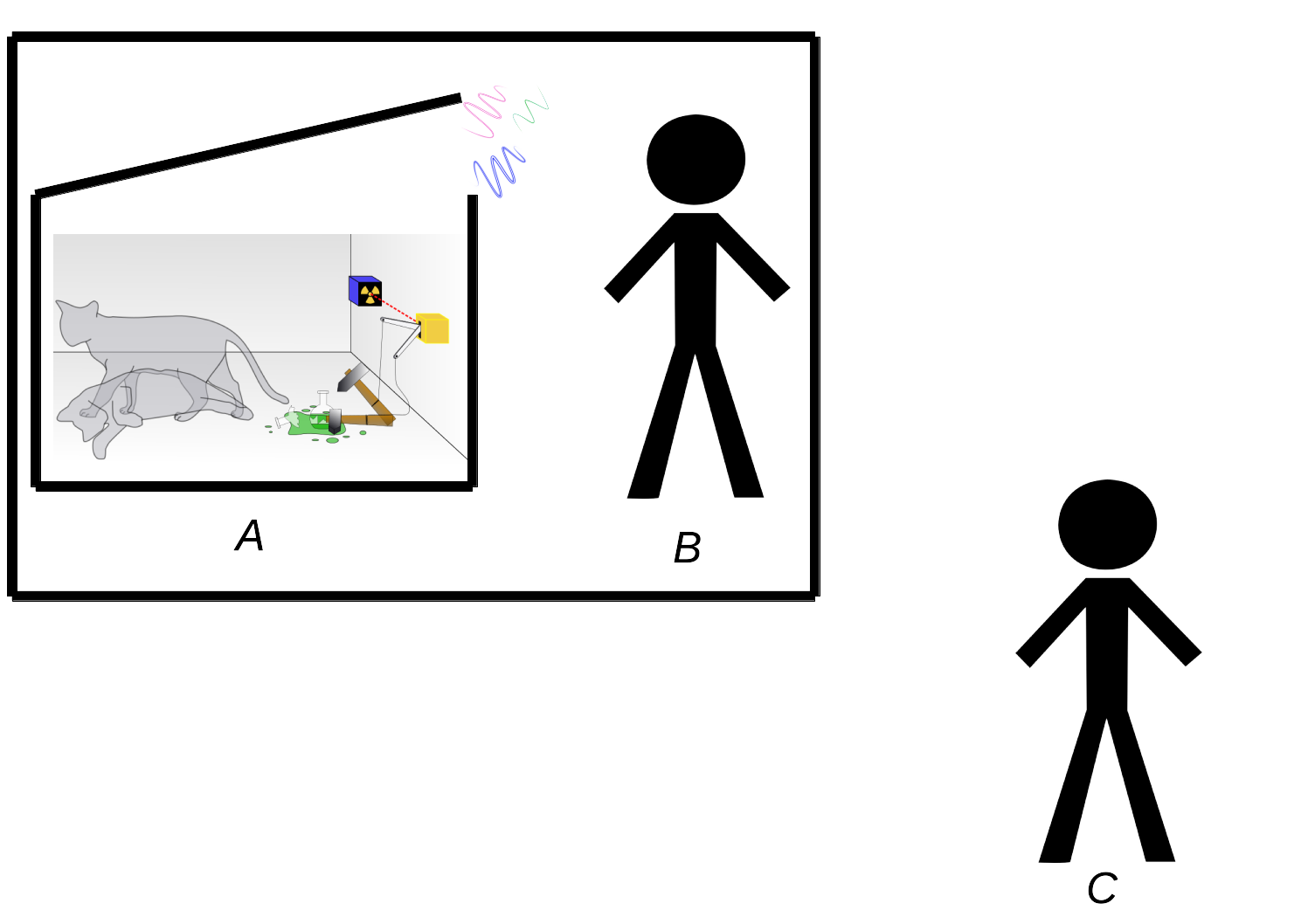}
\caption{Step 2: $A$ interacts with $B$'s environment, leading to a decoherence process. $B$ can now assign quantum probabilities to $A$'s state. All of this is still not part of $C$'s reality.}
\label{fig2}
\end{center}
\end{figure}

In the second step (figure \ref{fig2}), the box containing system $A$ is opened, allowing $A$ to interact with the environment inside the room. This interaction entangles $A$ with environmental degrees of freedom and produces records that are robust against further interference. It also allows $B$ to assign probabilities to possible outcomes concerning $A$. Since $B$ has not yet interacted directly with $A$, no definite fact about the cat has been obtained relative to $B$. Nor is any such fact available relative to $C$, who remains isolated from both $A$ and $B$. Decoherence has made records concerning $A$ stable within the physical context accessible to $B$ without thereby producing a definite outcome relative to either $B$ or $C$.

\begin{figure}[h!]
\begin{center}
\includegraphics[scale=0.2]{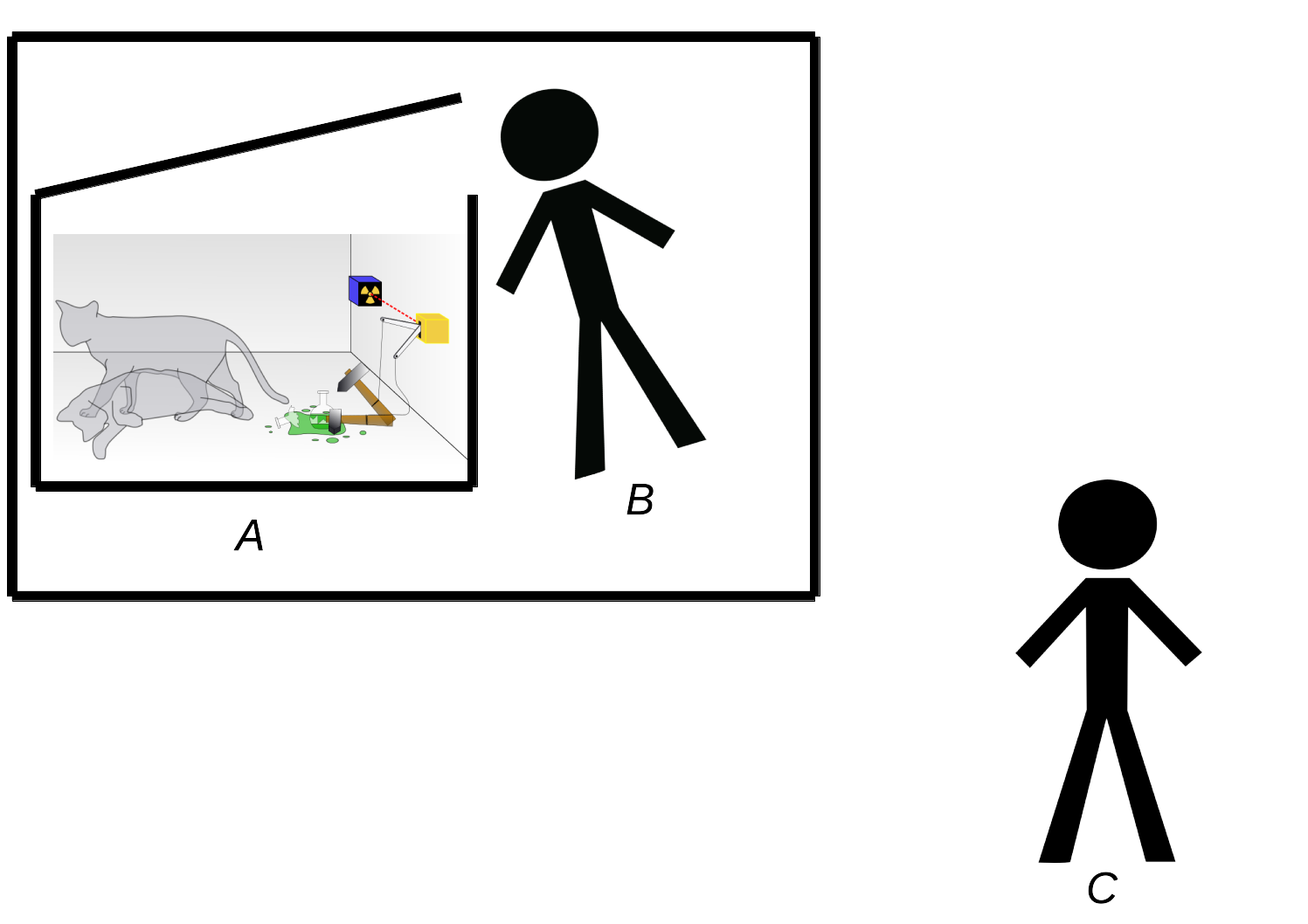}
\caption{Step 3: $A$ and $B$ interact. No fact about this interaction is yet available relative to $C$.}
\label{fig3}
\end{center}
\end{figure}

In the third step (figure \ref{fig3}), $B$ finally observes the system inside $A$ by looking inside the box. This observation constitutes a direct interaction between the observer $B$ and system $A$. As a result, $B$ can assign a definite outcome to the measurement inside system $A$, and a relative fact emerges for $B$.\footnote{It is important to stress once again that there is no literal physical collapse here. According to RQM, quantum mechanics is about transition amplitudes, not quantum states \emph{per se}.} $B$ observes, for example, that the cat is alive. This fact is now part of $B$’s reality, but it still does not exist for $C$, who remains outside the room with no interaction with systems $A$ or $B$. The interaction here highlights another key aspect of RQM: Facts only emerge through direct interactions between systems. Until $B$ looks inside the box, no fact exists for $B$ regarding the cat’s being alive (or dead). Only after interaction does such a fact relative to $B$ appears.

\begin{figure}[h!]
\begin{center}
\includegraphics[scale=0.2]{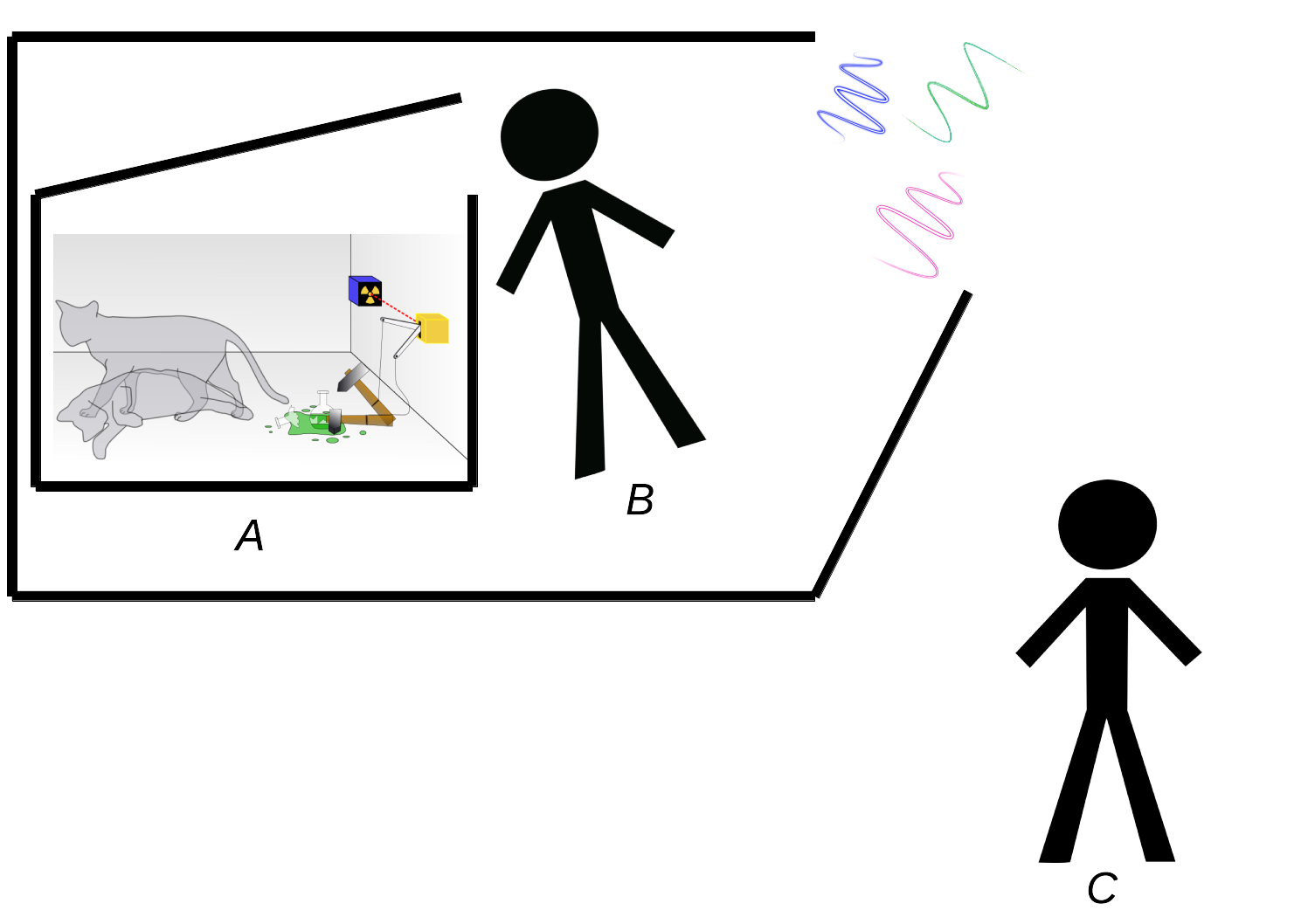}
\caption{Step 4: The system $(A,B)$ interacts with $C$'s environment. Thanks to decoherence, $C$ can now assign quantum probabilities to $(A,B)$'s state.}
\label{fig4}
\end{center}
\end{figure}

In the fourth step (figure \ref{fig4}), the room containing systems $A$ and $B$ is opened, allowing the composite system $(A,B)$ to interact with the environment outside the room. Relative to $C$, this interaction entangles $(A,B)$ with environmental degrees of freedom and suppresses interference between the relevant alternatives. It thereby allows $C$ to assign classical probabilities to possible outcomes concerning $(A,B)$ and makes the corresponding records robust against later interference. Since $C$ has not yet interacted directly with either $A$ or $B$, however, no definite fact about the composite system has been obtained relative to $C$. Such a fact emerges only through the direct interaction described below.

\begin{figure}[h!]
\begin{center}
\includegraphics[scale=0.2]{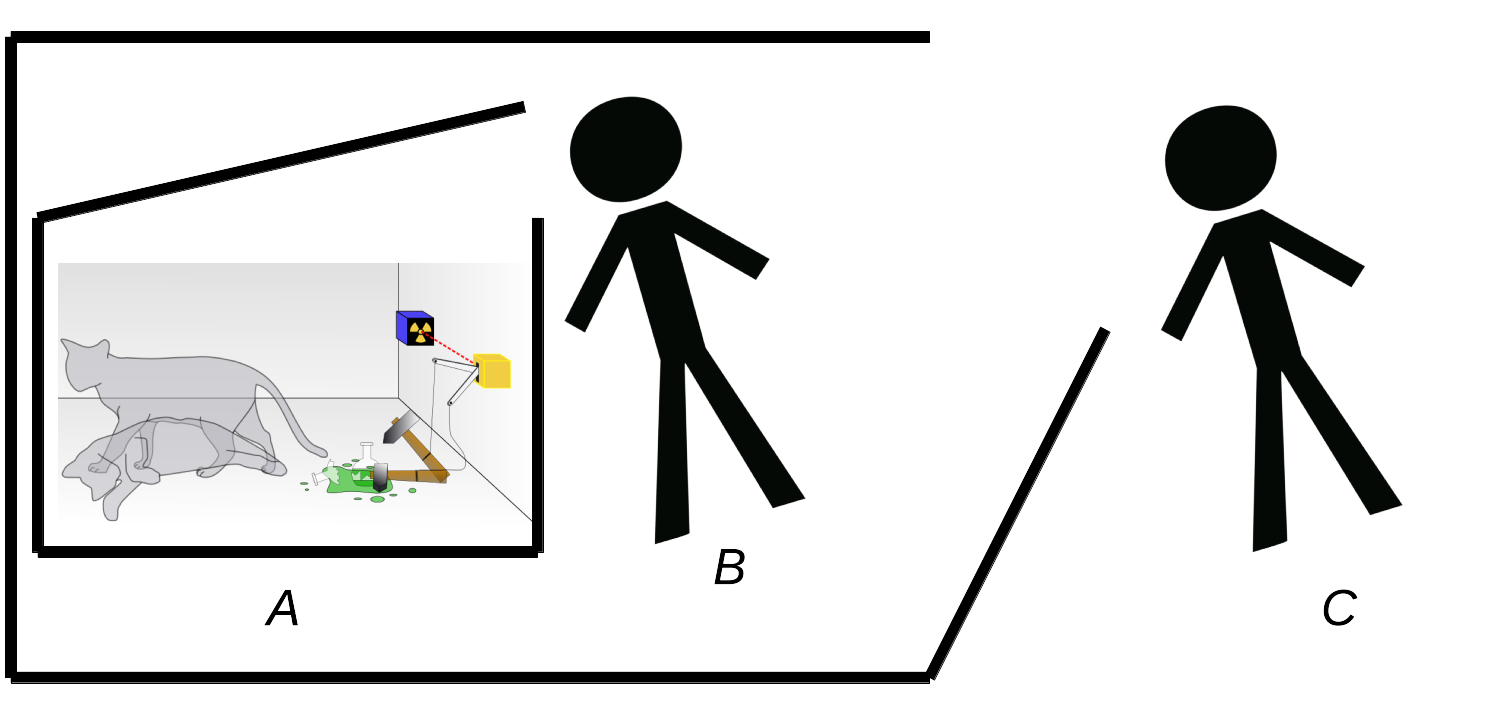}
\caption{Step 5: $C$ interacts with $(A,B)$. From $C$'s perspective, the interaction yields mutually consistent records concerning $A$ and $B$.}
\label{fig5}
\end{center}
\end{figure}

In the final step (figure \ref{fig5}), $C$ looks inside the room and observes the composite system $(A,B)$. At this moment, $C$ interacts with the system, and a definite relative fact emerges for $C$. From $C$'s perspective, the interaction yields a self-consistent set of facts concerning both the state of the cat in system $A$ and $B$'s report. At this point, original RQM does not require a direct comparison between $B$'s earlier relative fact and $C$'s later relative fact, since such a comparison is meaningful only relative to a further interaction. What matters, from $C$'s perspective, is that the interaction with the composite system $(A,B)$ yields a self-consistent set of facts: $C$'s record of the cat's state and $C$'s record of $B$'s report agree. This leaves open the delicate question of how, if at all, $B$'s earlier relative fact is to be related to the later facts available to $C$. RQM's standard answer is that no absolute comparison is available; there are only interaction-relative facts and the stable correlations that emerge among them. This final step showcases how RQM handles the apparent ambiguity of multiple observer perspectives: Through interaction and decoherence, observers can obtain mutually consistent records. Yet, these records remain fundamentally relational, with no absolute objectivity involved.

This idealized scenario illustrates the relational structure of facts in the formulation summarized by RQM1--RQM6. Facts arise through interactions between systems and obtain only relative to those systems. Decoherence then helps stabilize some of these facts across later interactions, making them available within the observers' shared physical context. Before the relevant interactions take place, however, each system is associated with its own quantum description, distinct from the others. This interpretation challenges the conventional notion of an observer-independent inventory of facts. The question then arises how RQM should be classified with respect to scientific realism, especially when realism is understood in a robust metaphysical sense.

\section{RQM and Robust Scientific Realism}
\label{sec:3}

As mentioned in section \ref{sec:1}, following \citet[section 1.2]{664}, scientific realism can be decomposed into three dimensions or theses. \emph{Metaphysical realism} is the idea that the world described by science exists independently of our minds and conceptual frameworks. The objects and structures described by scientific theories are real, regardless of whether or not they are observed. \emph{Semantic realism} asserts that scientific theories should be interpreted literally. The language of science is taken to refer directly to the entities and phenomena of the world, and the claims made by scientific theories are truth-apt---they can be either true or false depending on how they correspond to reality. Finally, \emph{epistemic realism} involves the commitment to the notion that scientific theories provide us with knowledge of the world. Theoretical claims, particularly those concerning unobservable entities like electrons or quantum states, are genuine contributions to our understanding of a mind-independent reality. 

This characterization fixes the target notion of robust scientific realism used in this section. RQM's central claim is that the facts described by quantum theory are physical and mind-independent, but also relative to the systems involved in an interaction. In this sense, RQM can claim realist credentials: it treats interaction-relative facts as genuine physical facts rather than subjective experiences. Scientific claims, on this view, are truth-apt insofar as they concern such relational facts---facts that obtain when two systems interact. Furthermore, these facts can support knowledge of actual physical interactions among systems. In this qualified sense, RQM retains semantic and epistemic realist commitments with respect to interaction-relative facts.

Relative to the conception fixed above, however, these realist commitments remain limited in a precise sense. Robust scientific realism takes scientific theories to describe one mind-independent world whose facts hang together as facts of a single reality. This single-world assumption plays an important role in explaining why scientific claims can be compared and integrated across contexts. RQM revises this picture. It starts from facts whose domains of validity are perspective-relative and reconstructs objectivity through stable records and reliable regularities within appropriate physical contexts. The resulting view can therefore be classified as a form of minimal or perspectival realism: it remains realist about physical facts while departing from the single-world metaphysics included in our more robust target.

Recalling the thought experiment discussed in the previous section, this departure becomes visible already at the first stage of the experiment. In that situation, a fact obtains relative to the cat inside the box, but no fact has yet obtained relative to $B$ or $C$ about the state of the atom or the cat. It is only after the appropriate interactions and decoherence processes have taken place that stable facts become available across the relevant physical context. This illustrates the central RQM idea: facts are not items in an observer-independent catalogue, later discovered from different perspectives. They arise in interactions and have a system-relative domain of validity.

To see why this is the case, let us distill three metaphysical tenets from the principles RQM1--RQM6 listed in the previous section. We may call the first tenet \emph{perspectivalism}: RQM asserts that there is no ``god's-eye view'' of reality. Facts obtain only relative to specific systems. The second tenet is \emph{relativism}: the constitution of reality is not a matter of absolute facts, but of facts that are true only relative to specific systems. Consequently, reality is distributed across different systems, and there is no single observer-independent inventory that contains all relative facts. The third tenet is \emph{coherence}: RQM does not allow facts with genuinely incompatible content to persist once the relevant perspectives have been physically related. According to this latter tenet, two non-interacting systems can \emph{prima facie} allow for mutually incompatible facts, but such an incompatibility is not absolute, since, according to the relativism tenet, these facts are not part of the same interaction-relative reality.

This last point distinguishes RQM from fragmentalist metaphysics in the style of \citet{770,771}. As the name suggests, fragmentalism posits that reality is composed of various ``fragments,'' each containing truths that may not be compatible with the truths in other fragments. Fine's original aim was to allow for the truth of tensed facts in contexts where there is no objective distinction between past, present, and future, as in special relativity. More recently, a fragmentalist proposal to interpret quantum superpositions in terms of actual yet incompatible facts about a system has been made by \citet{772}. RQM does not require this kind of fragmentation. It maintains that facts are relative to interactions between systems, but it does not allow incompatible facts to coexist across different perspectives after appropriate interactions relating such perspectives have taken place, as RQM6 states. This is why RQM does not fall prey to the ``third person problem'' highlighted by Wigner's friend scenario \citep{662}, of which the quantum experiment discussed in section \ref{sec:2} is a rendition.\footnote{But see \citet[section 3]{laud} for a critique of RQM's proposed solution to this problem.}

Are these three tenets enough to secure RQM's compatibility with scientific realism, especially in its metaphysical dimension? The answer is negative if scientific realism is understood in the robust sense fixed above. Decoherence plays a crucial role in stabilizing facts within specific contexts, but it does not guarantee the unification of all relative facts into one observer-independent world. This is acknowledged by \citet[p. 7]{696}:

\begin{quote}
[O]ne does not avoid [Relativism] by restricting to stable facts [...] How stable does a fact need to be before it is real? And with respect to what systems does it have to be stable, in order to be real? Any answer to these questions is bound to be as unsatisfactory [...] The alternative is to embrace the contextuality of the theory in full, and base its ontology on all relative facts.
\end{quote}

The passage shows that the departure from robust metaphysical realism belongs to RQM's philosophical profile. This position is made still more explicit by \citet{820} and \citet{821}, who treat the demand for a perspective-independent totality as a metaphysical addition rather than as a requirement of physical description. In these formulations, the absence of a world-building structure marks the intended boundary between perspectival and robust realism. Our question concerns what happens when one attempts to move RQM toward a more robust form of realism.

As things stand, decoherence explains the emergence of intersubjective coordination among observers. This accounts for the practical stability of shared records. Relative to the robust realist target adopted here, however, it does not explain why these records concern one observer-independent world. What remains absent is an account of the ``ontological glue'' that would render the many relative facts postulated by RQM parts of one and the same reality.

David Lewis famously provided a useful framework for understanding what constitutes a world-building relation \citep[][pp. 75--76]{284}. For a system of relations to play this world-building role, Lewis proposes four criteria: (i) the relations must be natural (naturalness); (ii) they must be pervasive, so that whenever two things are connected by a chain of relations, they also stand in a direct relation (pervasiveness); (iii) they must be capable of distinguishing interrelated entities by their positions within the relational structure (discrimination); and (iv) they must not supervene on the intrinsic natures of the \emph{relata} taken separately (externality).\footnote{Here these criteria serve as a model of the unifying structure demanded by robust scientific realism, without assuming that Lewis' proposal is its only possible analysis.} Spatial and temporal relations are the most straightforward candidates to play this world-building role.

It is not obvious that original RQM can provide a relation of this kind. Imagine we have a set of facts $\mathcal{F}$ holding in virtue of the interaction between systems $A$ and $B$, and another set of facts $\mathcal{F}'$ holding in virtue of the interaction between systems $C$ and $D$. Suppose that the couples of systems $(A,B)$ and $(C,D)$ are genuinely isolated, in the sense that they do not interact and do not even share the same environment. According to RQM, both $\mathcal{F}$ and $\mathcal{F}'$ are real, since each set of facts obtains relative to the relevant systems. Yet RQM has no further fact in virtue of which $\mathcal{F}$ and $\mathcal{F}'$ belong to one and the same observer-independent world. In the absence of interaction or a shared environment, there is no physical relation within the theory that unifies the two clusters of facts.

If we take Rovelli's reading that ``[t]he ontology of RQM is a sparse ontology of relational quantum events, not derived from any unique `underlying' representation'' \citep[section 3.2]{774}, this difficulty becomes sharper. The sparse-event proposal is a more metaphysically articulated reconstruction than the radical perspectivism described above, since it treats relative quantum events as constituents of an ontology. Under this reading, $\mathcal{F}$ comes from the quantum event consisting of the interaction between $A$ and $B$, while $\mathcal{F}'$ comes from the quantum event consisting of the interaction between $C$ and $D$. One may think that these two events, although isolated from each other, are nevertheless situated within the same world. On the Lewisian criterion adopted here, however, merely assigning them to a common ontology does not yet explain their coexistence. A world-building relation must connect them, while RQM as characterized above supplies no such relation between event clusters that neither interact nor share an environment. A possible reply to this would be that the two events are in fact connected through a system of external spatiotemporal relations, but this would constitute a spatiotemporal fact that, by construction, cannot belong either to $\mathcal{F}$ or $\mathcal{F}'$ unless it is an absolute fact, which would contradict the relativism tenet. In short, Rovelli's proposed ontology can discriminate between the two events and assert that both of them are equally real, but RQM gives it no resources to claim that the two events coexist in any meaningful sense in the absence of an interaction.\footnote{Note how the thought experiment presented in section \ref{sec:2} may be misleading because it seems to place systems $A$, $B$, and $C$ in the same physical space. In fact, this is not the case: if, for example, the cat was placed inside the box beforehand, then it would have interacted (at least) with $B$'s environment, thus stabilizing a host of facts, including those regarding the position of the cat relative to $B$. The correct way of conceiving the experiment is to idealize the situation such that $A$ ``came into being'' inside the sealed box (the same applying to $B$ inside the room, to exclude previous interaction with $C$'s environment). In other words, a spatiotemporal representation of the full experiment can only be achieved \emph{ex post}, when all interactions have taken place. This is admittedly a strong idealization, and it is not meant to describe an ordinary macroscopic laboratory situation. Its role is heuristic: it isolates the metaphysical question whether RQM contains resources to connect relative facts in the absence of prior interactions or a shared environment.} The upshot of this discussion challenges the very idea that the world according to RQM is constituted by a sparse galaxy of flashes (i.e., relational quantum events). Talk of a ``galaxy'' is tempting, but it is also potentially misleading: it suggests a common arena, or at least a network of relations, in virtue of which the flashes jointly belong to one world. Yet this is precisely what RQM cannot simply presuppose. If the only fundamental facts are interaction-relative quantum events, then the claim that these events together constitute a world requires an account of the relations that bind them together. Without such an account, quantum events are real, but their unity as one world remains unexplained. The sparse-ontology reading therefore does not yet establish that RQM is a ``single-world'' interpretation in the robust sense at issue, since no unifying relation is specified between isolated events or clusters of events.\footnote{\citet{766} came close to this issue by describing the mutually incomparable sets of relative facts associated with different systems as ``island universes.'' In Pienaar's argument, however, this ontology arises only if RQM6 is rejected. Our concern is different: even if RQM6 is retained, isolated clusters of relative facts still require a relation in virtue of which they belong to one world.}

This is the sense in which RQM departs from robust scientific realism. Referring to this, Rovelli's own formulation is apt:

\begin{quote}
There is nothing in RQM that contradicts the assumption that the world is ``out there'', irrespectively of our mental states, or perceptions. In this weak sense RQM is consistent with realism.
\citep[section 3.2]{774}
\end{quote}

Therefore, there is no doubt that RQM is a realist interpretation of quantum mechanics. But, as we have seen, this form of realism is weaker than the robust metaphysical scientific realism defined here. This point becomes relevant when considering the project of recovering stronger objectivity while preserving RQM's relational foundations. The next sections examine the most important attempt to do so \citep{Adlam:2022,Adlam:2023}.

\section{Reinterpreting the Framework: Cross-Perspective Links}
\label{sec:4}

Keeping in mind postulate RQM4, which \citet{Adlam:2023} refer to as \textbf{Relativity of Comparisons}, consider a case where an agent, Bob, knows that another agent, Alice, is measuring a variable $V$ on a system $S$. Suppose Alice performs the measurement and registers a determinate outcome $M_A$. Later, Bob also measures $S$ in the same basis and obtains an outcome $M^S_B$, which he interprets as potentially conveying information about Alice's earlier result. Subsequently, Bob directly interacts with Alice---that is, in the terminology of Adlam and Rovelli, Bob measures Alice---and obtains a new outcome $M^A_B$, interpreted as a pointer reading of her previous measurement. This could amount, for example, to Bob simply asking Alice about her result \citep[p. 5]{Adlam:2023}.

This setting raises the question: what relations should we expect among the outcomes $M_A$, $M^S_B$, and $M^A_B$ according to RQM? As discussed in section \ref{sec:2}, the principle RQM6 (\textbf{Shared Facts}, which Adlam and Rovelli also call \textbf{Internally Consistent Descriptions}) implies that $M^S_B$ and $M^A_B$ will agree. However, this leaves unanswered whether $M^S_B$ and $M^A_B$ match Alice's original result $M_A$. As \citet[p. 5]{Adlam:2023} observe:

\begin{quote}
Unitary quantum mechanics does not provide any mechanism for a single measurement outcome to be selected and actualized for Alice in the first place, so it certainly cannot tell us anything about the relationship between her outcome and Bob's outcome [...].
\end{quote}

They go on to note that the principle of \textbf{Relativity of Comparisons} further implies:

\begin{quote}
[I]t is not even meaningful in this version of RQM to ask about the relationship between Alice's perspective and Bob's perspective, so we certainly cannot hope for any guarantee that Bob's measurement outcomes will match Alice's since relativity of comparisons denies that there is any fact at all about whether or not they match.
\citep[p. 5]{Adlam:2023}
\end{quote}

As a consequence:

\begin{quote}
[T]here is no way for anybody but Alice to ever find out what Alice's measurement result was. Even when Alice tries to communicate to other observers what result she saw, internally consistent descriptions [i.e., RQM6] guarantees that everyone will always perceive her to be agreeing with them, and thus no form of communication will ever bridge the gap between Alice's perspective and the other observers around her.
\citep[p. 5]{Adlam:2023}
\end{quote}

The implication is problematic for RQM: in its original formulation, the interpretation appears to lack the resources to ensure genuine intersubjective agreement. As \citet{766} has also noted, this threatens the possibility of communication between observers. Since scientific practice relies on shared observations and reproducibility, this conclusion is problematic. \citet{Adlam:2022} emphasizes that experimental outcomes and their communication form the core of scientific activity. Thus, if RQM renders such communication metaphysically suspect, a revision is warranted.

To address this issue, \citet{Adlam:2023} propose to replace RQM4 with a new postulate, Cross-Perspective Links:

\begin{quote}
\textbf{RQM4* Cross-Perspective Links (CPL):} In a scenario where some observer Alice measures a variable $V$ of a system $S$, then provided that Alice does not undergo any interactions that destroy the information about $V$ stored in Alice's physical variables, if Bob subsequently measures the physical variable representing Alice's information about the variable $V$, then Bob's measurement result will match Alice's measurement result.
\citep[p. 7]{Adlam:2023}
\end{quote}

The motivation for CPL is to safeguard intersubjective agreement. It also has a concrete physical interpretation. It encodes what Adlam and Rovelli call the {\em physicality of information}. Alice's information about the variable $V$, stored in her internal state $M_A$, must be accessible to other observers via physical interactions. For instance, Bob can measure Alice's pointer variable and thereby obtain information both about her result relative to her and about the value of $V$ relative to him. CPL applies only if this information has not been erased or overwritten before Bob's interaction. 

Adlam and Rovelli use the expression ``information stored in Alice's physical variables'' in a deliberately loose sense: it means that the information can be accessed through subsequent physical interactions. They mention a persisting ontic state as one possible implementation and subsequently develop a history-based account in which systems lack observer-independent states persisting through time.\footnote{\citet[pp. 7, 11--13]{Adlam:2023}. The ontological consequences of this account will be further discussed in section \ref{sec:5}.} Information is therefore physical in the sense relevant to CPL: it is accessible through appropriate physical interactions.

When combined with the principle of \textbf{Shared Facts}, RQM6, CPL secures cross-perspectival agreement under the relevant physical conditions. By RQM6, if Bob measures both $S$ and Alice, then $M^S_B=M^A_B$. By CPL, provided that Alice's record remains undisturbed, Bob's measurement of Alice yields $M^A_B=M_A$. It follows that $M^S_B=M_A$. Adlam and Rovelli further argue that the same equality holds if Bob measures $V$ directly on $S$ rather than measuring Alice, provided that neither $S$ nor Alice has undergone a relevant disturbance since their original interaction \citep[p. 9]{Adlam:2023}. In this way, CPL makes genuine intersubjective agreement possible.

More broadly, CPL plays a central role in the emergence of a shared macroscopic reality. As emphasized in \citet{696}, decoherence is responsible for the stability of facts across measurement contexts. CPL ensures that once a measurement outcome has decohered relative to one observer, its stability extends to others as well. In our running example, Alice's measurement outcome is determinate relative to her. Even prior to any direct interaction, decoherence allows Bob to reason as if the relevant variable had a definite but unknown value relative to him. In such cases, Bob's epistemic stance toward the outcome is expressed via a classical mixture, not a quantum superposition. This mixture encodes Bob's ignorance about Alice's result, not any quantum uncertainty \citep[p. 9]{Adlam:2023}.

A further implication of CPL is that Bob's description of Alice's result relative to him can be replaced by her result relative to herself, since CPL guarantees their equivalence. Consequently, a domain of stable, observer-independent facts emerges, forming a shared macroscopic reality. In this revised RQM, not everything is relational: certain outcomes are objective, since they are encoded in physical variables accessible to any agent. This constitutes a significant departure from the original formulations of RQM \citep{669,696}.\footnote{Rovelli has recently distinguished two ways of understanding CPL \citep{814}. On the strong reading, CPL is an additional postulate that makes the occurrence of relative quantum events an observer-independent matter of fact. This is the reading primarily associated with the Adlam--Rovelli revision and the one examined in what follows. On the weaker reading, CPL is understood from within a given perspective: it codifies the assumptions an agent such as Alice can safely make about another agent's reports without introducing any absolute fact about what occurred relative to that agent. This weaker reading preserves the radical perspectivalism of original RQM, but for that reason it does not address the metaphysical worry raised in section \ref{sec:3}. It secures reliable communication within a perspective, while leaving open the question of how the corresponding relative facts are unified within one world.}

To illustrate this, let us return to the experiment described in section \ref{sec:2}. Initially, system $A$ and observers $B$ and $C$ inhabit mutually disconnected realities: there are no stable facts about the cat's state shared among them. Once the box is opened, $A$ becomes entangled with the environment in $B$'s room. At this point, decoherence occurs, and $B$ can assign probabilities to the possible state of system $A$ (figure \ref{fig2}). Such probabilities, however, do not represent the state of $A$ relative to the cat, but only the possible measurement results relative to $B$.

As depicted in figure \ref{fig3}, when $B$ observes the cat, a definite value $v$ obtains relative to him. In original RQM, the occurrence of this event is itself relative to $B$. On the strong reading of CPL, the occurrence of the event in which the cat has value $v$ relative to $B$ is observer-independent, although the value $v$ remains relative to $B$. It does not thereby become a fact relative to $C$ before an appropriate interaction. CPL instead constrains what $C$ will find if $C$ later accesses $B$'s undisturbed record under the relevant conditions. Until then, $C$ may continue to assign a superposition to the composite system $(A,B)$. Adlam and Rovelli regard this relational state as a complete description of the facts relative to $C$. We argue that the observer-independent occurrence of the earlier event gives this state an additional epistemic function: alongside describing the facts relative to $C$, it encodes $C$'s limited access to an event whose occurrence is already fixed. On our reading, this marks a significant shift from the metaphysical profile of original RQM.

Before concluding this section, it is important to clarify the ontological status of quantum events and states in this revised framework. Quantum events---that is, interactions where variables of one system acquire definite values relative to another---are now absolute and observer-independent. However, quantum states remain relational. If observer $A$ measures $V$ on $S$ and finds value $v$, then $v$ is a fact for $A$. Until other observers interact with $A$ or $S$, $v$ does not appear in their quantum states. In this sense, as Adlam and Rovelli emphasize, even in RQM with CPL, values of variables remain relative. More recently, \citet[section 3]{Adlam:2026} has developed RQM with CPL as a form of ``inherent-dynamical relationalism.'' Quantum states describe possible interactions relative to physical systems, while some facts about measurement outcomes and their relations are absolute. She presents this departure from orthodox RQM as an independently motivated alternative, making explicit the shift in metaphysical commitments examined here.

\section{RQM with CPL: A Critical Analysis}
\label{sec:5}

Having introduced the CPL formulation of RQM, we now turn to its most salient metaphysical consequences. The discussion that follows concerns the strong reading of CPL distinguished above: the reading on which CPL does more than codify expectations internal to a given perspective and instead helps secure observer-independent facts across perspectives. This reading shows how RQM can try to recover a stronger form of objectivity. It also generates the main tensions examined in this section. The perspectival versions of RQM discussed in section \ref{sec:3}, including the weaker reading of CPL, fall outside the scope of this critique.

We begin with the status of relational quantum states. Adlam and Rovelli emphasize that ``\emph{[i]f information is physical, then knowledge also is physical}'' \citep[p. 14]{Adlam:2023}, leading them to the striking conclusion that no sharp distinction can be drawn between ontic and epistemic states. At the same time, they maintain that in RQM with CPL, systems do not possess observer-independent ontic states that persist through time storing their variables; rather, physical variables have values, relative to some observers, ``\emph{only during quantum events}'' \citep[p. 11]{Adlam:2023}. They also argue that their framework neither violates unitarity nor introduces privileged reference frames. These claims are central to the revised interpretation. In what follows, we assess whether they can be jointly maintained.

\subsection{Relational Quantum States: Ontic, Epistemic, or Both?}

To understand what relational quantum states represent in this revised framework, we must examine Adlam and Rovelli's account of agents' ontic states. The difficulty is that CPL seems to require physically stored information that remains accessible across time, while the revised framework denies that systems possess observer-independent ontic states persisting through time. After introducing CPL, they write:

\begin{quote}
To say that information is ``stored in Alice’s physical variables''
simply means it is the case that other observers can access that information by means of subsequent physical interactions. One way of fleshing out this idea would be to say that Alice literally has an ontic state persisting over time that stores those physical variables, but this is not the only possible route.\\ (\citealp{Adlam:2023}, p.~7)
\end{quote}

\noindent Their preferred implementation retains the idea that variables have values only during quantum events:

\begin{quote}
[A]lthough there are observer-independent facts about quantum events, systems do not have observer-independent ontic states which persist through time storing their variables: Variables are only ever defined instantaneously, and thus the only ``states'' in RQM are the relational quantum states, which of course are not observer-independent.\\ (\emph{ibid}., p.~11)
\end{quote}

To assess the tension between this implementation and the temporal accessibility required by CPL, consider the scenario from section~\ref{sec:4}. Alice stores information about her measurement result in physical variables that must be accessible to others---and this information, according to CPL, must persist until it is overwritten or erased. Other agents may not interact with her immediately after the measurement, so her outcome must remain accessible for an indeterminate period. Thus, the principle of information physicality seems in tension with the claim that systems lack persisting ontic states.

Furthermore, Adlam and Rovelli suggest that:

\begin{quote}
[E]ach interaction involving $S$ can be thought of as ``looking back'' at the most recent interactions involving $S$ to determine the outcome of the new interaction. In this picture, systems do not have states; they just have histories.\\ (\emph{ibid.}, p.~13)
\end{quote}

This idea of a ``history'' suggests a temporally extended physical substratum. Indeed, they concede:

\begin{quote}
[S]ince CPL requires that the choice of which value becomes definite in a quantum event at one time will often depend on the values of variables in previous quantum events, this means there must be a nonlocal dependence of quantum events on one another.\\ (\emph{ibid.}, p.~11)
\end{quote}

Given that past interactions influence current outcomes, and that the results of those interactions are physically accessible, the denial of ontic states becomes increasingly problematic. If one avoids the term ``ontic state,'' one still must posit a physical substratum to preserve the physicality of information.

This conclusion is bolstered by Adlam and Rovelli's own claim that:

\begin{quote}
[I]f we accept that information is always physical, then \emph{knowledge} is physical; therefore, there can be no sharp distinction between epistemic and ontic approaches, since knowledge itself is ontic.\\\ (\citealp{Adlam:2023}, p.~14)
\end{quote}

If knowledge is stored in physical variables accessible to others, and if systems possess histories, then they must also possess temporally extended ontic states.\footnote{Alternatively, it seems inconsistent to claim that quantum events generate observer-independent stable facts---which must be accessible through some physical substratum (if one prefers to avoid the metaphysically loaded expression ``ontic state'')---but systems do not possess some physical states storing their variables. Moreover, even granting that the actualization of variables’ values is instantaneous, the information stored in such variables must remain accessible in time in virtue of CPL. To claim that variables' values are only defined in the very moment of actualization would in fact plainly contradict the physicality of information.}

However, even if RQM with CPL assigns an ontic status to information and knowledge in this sense, the ontic/epistemic distinction continues to do important work within the framework. Consider the setup from section~\ref {sec:4} again. Before Alice measures $V$ on $S$, her relational state expresses an \emph{objective} probability, for $S$ is not yet in an eigenstate of $V$, and its state is described by a standard quantum superposition. After measurement, it records a definite result---an ontic state of affairs relative to her, made accessible to others via CPL. Bob, by contrast, has not interacted with either Alice or $S$ and remains ignorant of her result. His relational state expresses not a physical fact, but subjective ignorance. As \citet{Adlam:2023} put it:

\begin{quote}
[T]he value of $V$ can be considered stable for Bob if in computing the probability for some other variable $Q$ to take the value $q$ relative to Bob during a subsequent interaction involving Bob, and we can write the following:
$$P(q^B)=\sum_iP(q|v_i) P(v{_i}^A)$$
The point is that this expression looks like a classical mixture; there is no interference between branches of the superposition, and thus if this expression holds, Bob can reason as if $V$ has some definite but {\em unknown value relative to him}.\\ (p.~9, emphasis added)
\end{quote}

\noindent This shows that Bob's quantum state also has an epistemic function: it encodes his ignorance of a value already definite relative to Alice and recoverable under the conditions specified by CPL.\footnote{According to the strong reading of CPL, observer-independence attaches to the occurrence of Alice's measurement event. The value obtained remains relative to Alice. CPL nevertheless constrains what Bob will find if he later accesses Alice's undisturbed record. Bob's relational state can therefore retain an ontic role relative to him while also representing his limited access to Alice's earlier result. This differs from the original version of RQM, where the occurrence of Alice's event itself remained perspective-relative.} \citet{Stacey:2022} reaches a similar conclusion, noting that while Bob may act as if a cross-perspective link exists, this is only an expectation, not a description of reality. Thus, on the strong reading of CPL, the ontic/epistemic distinction remains operative: the fact encoded in Alice's physical variables is ontic, while Bob's relational state represents his limited access to that fact.\footnote{Cf.\ \citet{Lewis:2024} for a similar objection.}

This also affects how probabilities are understood. Alice's pre-measurement state can be read as encoding objective chances, while Bob's post-measurement state, prior to interaction with Alice or $S$, represents ignorance about an already definite outcome. RQM with CPL therefore appears to require a mixed account of quantum probabilities: Some probabilities track objective possibilities prior to actualization, while others encode limited epistemic access to facts already made definite by previous interactions. This is not necessarily incoherent, but it requires clarification. In particular, the relationalist owes an account of how these different uses of probability fit together within a single interpretation of the quantum formalism.

\subsection{Unitarity and Decoherence}

Adlam and Rovelli insist that quantum dynamics remain fully unitary in RQM with CPL: there is no collapse, and wave functions are not physical entities. Definite outcomes emerge through decoherence processes, as previously emphasized in \citet{696}.

According to them:

\begin{quote}
[Decoherence] picks out a basis that is dynamically favored and then disseminates information stored in that basis through the environment [...]. Typically, we would expect that the decoherence basis will favor at most one of the variables that took on a value during the original interaction, so \emph{decoherence effectively selects one variable out of the conjunction of variables that appeared in the original quantum event.} It is that variable that then has a definite value in the perspective of the conscious observer.\\ (\citealp{Adlam:2023}, p.~16, emphasis added)
\end{quote}

The explanatory burden changes once CPL is introduced. RQM takes definite outcomes to arise through interactions, while decoherence explains why some of these outcomes become stable across later interactions. CPL adds a further requirement: an interaction, described unitarily from other perspectives, must give rise to an observer-independent fact whose record is subsequently guaranteed to be preserved across perspectives. Decoherence explains the suppression of interference and the stability of effective records, but it does not by itself explain why one outcome, rather than another, becomes actual. Hence, the combination of interaction, decoherence, and CPL still leaves unclear what physical mechanism underwrites the emergence of definite observer-independent events.

This limitation has long been acknowledged in the literature. Both \citet{349} and \citet{Schosshauer:2005} argue that decoherence explains the \emph{appearance} of classicality but does not solve the measurement problem. \citet{348} rightly stresses, in our opinion, that decoherence must be embedded within a broader interpretive framework, such as Bohm, GRW, or Everett (to this extent, see also the discussion in \citealp{726}). Absent such a framework, unitary dynamics alone cannot account for definite measurement results. This point has been pressed specifically against RQM by \citet{813}. They argue that the appeal to decoherence in RQM risks begging the question: In order to treat the reduced density matrix as a proper classical mixture, one already has to assume the emergence of the kind of stable fact that decoherence was supposed to explain. The worry is especially acute in the present context. CPL requires stable records that can support cross-perspective agreement, but decoherence can explain only why interference becomes negligible for suitable observables. It does not supply, on its own, the additional ontology or dynamics needed to explain why a particular observer-independent record obtains.

In sum, Adlam and Rovelli's reliance on decoherence leaves a key explanatory gap. The CPL formulation may make outcomes stable and intersubjective, but it does not explain why one outcome is actualized rather than another. Thus, this version of RQM seems to be incomplete as far as the dynamics of the theory is concerned.

\subsection{Privileged Reference Frames?}

\begin{figure}[h!]
\begin{center}
   \includegraphics[scale=0.6]{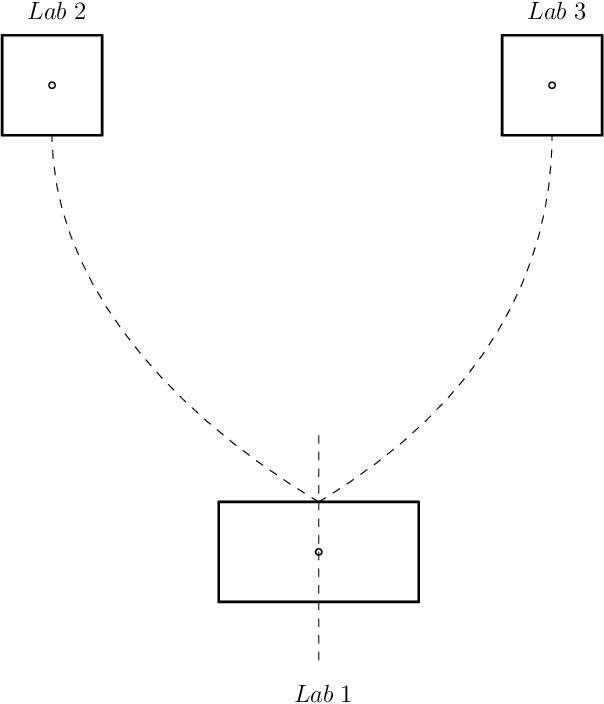}
    \caption{Preparation phase of the Einstein-boxes experiment: A quantum particle is placed in a box and the box is split into two spatially separated halves.}
    \label{fig6}
\end{center}
\end{figure}

Adlam and Rovelli maintain that RQM with CPL, while admitting nonlocality, does not introduce quantum events that define privileged reference frames---as other interpretations of the quantum formalism do (cf.\ the discussion in \citealp{238}). To test this statement, consider the Einstein-boxes thought experiment (Figure~\ref{fig6}): An electron is placed in a box, which is then divided into two sealed halves. Box 1 is sent to Lab 2, and Box 2 to Lab 3---located in spacelike-separated regions. According to standard QM, prior to measurement, the probability of finding the particle is uniformly distributed over the total volume of the box, so there is a 50\% chance of finding it in either half.

\begin{figure}[h!]
  \begin{center}
   \includegraphics[scale=0.6]{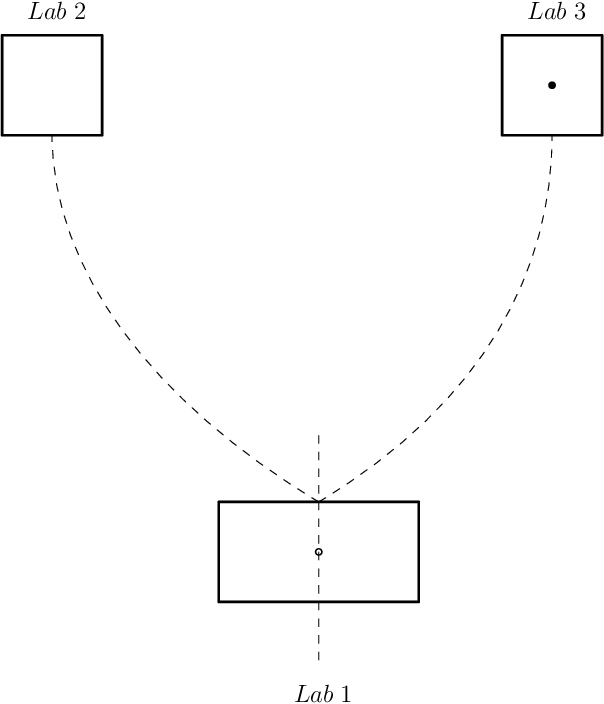}
   \caption{Measurement in the Einstein-boxes experiment: The particle is found in one half of the box, instantaneously generating an observer-independent fact in RQM with CPL.}
\label{fig7}
\end{center}
\end{figure}

Suppose the particle is found in Lab 3 (Figure~\ref{fig7}). In standard QM, this constitutes a nonlocal but absolute event. In RQM with CPL, the event is still absolute---a stable fact independent of observer perspective. Any other observer still in ignorance will describe the system via a superposition, expressing their epistemic uncertainty. But the measurement outcome itself is now fixed.

In this sense, CPL marks a significant departure from Rovelli’s original anti-collapse framework. While the original RQM allowed each frame’s relational description to be ontologically valid, CPL prioritizes the frame in which the measurement occurred, treating the outcome as an observer-independent fact. The appearance of epistemic uncertainty in other frames does not reflect an equally valid ontology, but a lack of access to the now-fixed measurement result.

As \citet{Lahti:2023} put it:

\begin{quote}
Though remedying the possible lack of objectivity of the description, our reading of [the CPL tenet] [...] rather suggests that this postulate is a disguised form of the projection postulate leading to a `global collapse' of the state of the interacting pair. (p.~2)
\end{quote}

Moreover, in another frame $F'$ where the measurement has not yet occurred, the particle remains in a superposition. In original RQM, this was acceptable: each frame's relational description was ontologically valid, since no objective spatiotemporal fact connected the frames in the absence of a direct interaction. With CPL, the situation changes. The measurement outcome is fixed as an observer-independent fact, while the superposition assigned in another frame expresses only limited access to that fact. Thus, RQM with CPL appears to privilege the frame in which the measurement event occurs, despite the stated aim of avoiding privileged reference frames. The charge of collapse-like behavior has already been raised in the literature; our point is that this charge reveals how the CPL revision fits into the broader dilemma developed in this paper. Once measurement outcomes are treated as observer-independent facts, relational descriptions in other frames can no longer be understood as equally valid ontic descriptions. They become epistemic representations of limited access to a fact already fixed elsewhere. This is the kind of structural asymmetry that original RQM was designed to avoid.

\section{Conclusion}\label{sec:6}

The argument developed here turns on a distinction between two ambitions pursued under the heading of RQM. One develops relationality into a form of naturalistic perspectivism. The other supplements the relational framework with enough structure to support robust realist objectivity. Much of the apparent dispute over RQM's realism comes from moving between these ambitions without marking the transition. Once they are separated, perspectival RQM can be assessed on its own terms, while metaphysically strengthened versions can be assessed by the additional commitments they introduce. Our criticism concerns the latter enterprise.

CPL brings the stakes of this distinction into focus. On the strong reading developed by \citet{Adlam:2023}, cross-perspective agreement is secured through observer-independent occurrences of quantum events and constraints on what later interactions can reveal. The physical accessibility of earlier results also calls for an account of how the relevant information is preserved across time. These commitments may be defensible, but their compatibility with the relational foundations of RQM requires further argument.

The next step for RQM is a sharper articulation of these alternatives. Perspectival accounts like \citet{821} must explain how the coupling or merging of perspectives supports scientific objectivity without presupposing a perspective-independent totality of facts. Strong CPL accounts must identify the physical basis of diachronic information access and cross-perspective consistency, while showing how that structure fits a genuinely relational ontology. RQM's future development depends on matching each conception of objectivity with the metaphysical resources needed to sustain it.

\pdfbookmark[1]{Acknowledgements}{acknowledgements}
\begin{center}
\textbf{Acknowledgements}:
\end{center}
Andrea Oldofredi gratefully acknowledges financial support from the Portuguese Foundation for Science and Technology, grant No. 2023.07796.CEECIND (\url{https://doi.org/10.54499/2023.07796.CEECIND/CP2891/CT0016}). Antonio Vassallo's research was supported by the Polish National Science Centre, grant No. 2023/49/B/HS1/01091.

\bibliography{biblio}

\end{document}